\documentclass[sigconf,nonacm]{acmart}
\usepackage{array}

\begin{document}

\title[AcreWise]{\textit{AcreWise}: AI-Mediated Decision Support for Illinois Farmers}

\author{Yang Hong}
\affiliation[obeypunctuation=true]{%
  \institution{UIUC}, \country{USA}
} \email{yangh9@illinois.edu}

\author{A.T.M Mizanur Rahman}
\affiliation[obeypunctuation=true]{%
  \institution{UIUC}, \country{USA}
} \email{amr12@illinois.edu}

\author{Zepei Li}
\affiliation[obeypunctuation=true]{%
  \institution{UIUC}, \country{USA}
}\email{zepeili2@illinois.edu}

\author{Ricky Kim}
\affiliation[obeypunctuation=true]{%
  \institution{UIUC}, \country{USA}
}\email{rickyk2@illinois.edu}

\author{Miss Rokeya Akter}
\affiliation[obeypunctuation=true]{%
  \institution{Khwaja Yunus Ali University}, \country{Bangladesh}
}\email{rokeya.cse@kyau.edu.bd}

\author{Zinnat Sultana}
\affiliation[obeypunctuation=true]{%
  \institution{S.M.R. Law College}, \country{Bangladesh}
}\email{zinnat1409@gmail.com}

\author{Sharifa Sultana}
\affiliation[obeypunctuation=true]{%
  \institution{UIUC}, \country{USA}
}\email{sharifas@illinois.edu}

\renewcommand{\shortauthors}{Hong et al.}

\begin{abstract}
Farmers decide what to plant, when to harvest, where to sell, whether to store, and which assistance programs to use, and each choice constrains the others. The support available to them is split across separate tools, services, and advisors. We report the first two phases of a study of AI-mediated decision support for rural Illinois farmers. We first analyzed HCI and agricultural decision-support literature, alongside existing tools and services, and identified five challenges: scattered information, separate support for connected decisions, advice that is hard to check, AI advice set apart from trusted people, and limited control over records. We then translated these challenges into five design goals and built AcreWise, a mobile prototype that joins crop planning, marketing, storage, and subsidy support.
\end{abstract}



\maketitle

\section{Introduction}
\label{sec:intro}

Decisions on a grain farm are tied together. When Chinese demand for U.S. soybeans fell in 2025, many farmers stored their crop and waited for better prices~\cite{polansek2025Reuters}. Stored soybeans could then leave too little room for the corn harvested later in the season~\cite{ruizSandoval2025WGLT}, and paying for outside storage could cut into profit~\cite{bauer2025HarvestPublicMedia}. What to plant, when and where to sell, whether to store, and which support programs to use all shape one another~\cite{haigh2015decisionpoints,mardaneh2021grain}. Margins leave little room for error: the USDA forecasts that U.S. net farm income will fall 2.6\% in 2026, to \$158.4 billion~\cite{usdaERS2026Income}.

Farmers already use digital tools for these decisions. In a 2024 survey, 61\% of U.S. farmers used digital agronomy tools~\cite{mckinsey2024FarmerInsights}, and 23\% of North American farmers now report using generative AI for farm tasks~\cite{mckinsey2026FarmerInsights}. They also consult extension services, grain buyers, government agencies, and other farmers. Yet each source tends to cover one part of the problem. Prior systems help farmers find videos~\cite{cuendet2013VideoKheti}, locate agricultural businesses~\cite{raghunath2024EKichabi}, record crop information~\cite{chen2025InformationTracking}, plan grain logistics~\cite{mardaneh2021grain}, understand a crop recommendation~\cite{dhingra2026krishi}, or calculate costs with an advisor~\cite{leshed2018CalcuCafe}. Less attention has gone to bringing these forms of support together while preserving farmers' knowledge, judgment, and control.

We ask two research questions:

\begin{itemize}
\item
  \textbf{RQ1:} What information sources, tools, and services support farmers' decision-making, and what challenges remain across interconnected farming activities?
\item
  \textbf{RQ2:} How can we design a hybrid, AI-mediated system that addresses these challenges while preserving farmers' agency?
\end{itemize}

This paper makes three contributions: (1) an analysis of literature and existing tools that identifies five challenges in farm decision support; (2) five design goals that respond to them; and (3) AcreWise, a mobile prototype that puts the goals into practice for a corn farm in central Illinois.

\section{Literature Analysis}
\label{sec:literature}

\subsection{Review Process}

We reviewed two kinds of sources: research on how farmers find information and make decisions, and the tools and services that support those decisions today. The research came from HCI and agricultural sciences. For each paper, tool, or service, we noted the farm decision it supports, how it supports that decision, and the limitations reported or observed. We grouped these limitations into themes, resolving disagreements through discussion, which produced five challenges.

\subsection{Five Challenges}

\begin{table*}[t]
\caption{Agricultural systems from the review, what they support, and what stays outside their scope.} \vspace{-10pt}
\label{tab:1}
\small
\begin{tabular}{@{}>{\raggedright\arraybackslash}p{0.175\textwidth}>{\raggedright\arraybackslash}p{0.2\textwidth}>{\raggedright\arraybackslash}p{0.32\textwidth}>{\raggedright\arraybackslash}p{0.25\textwidth}@{}}
\toprule
System & Supports & How & Outside its scope \\
\midrule
VideoKheti~\cite{cuendet2013VideoKheti} & Finding farming videos & Speech, graphics, and touch for farmers with limited literacy & Reaching services; comparing decisions \\
eKichabi v2~\cite{raghunath2024EKichabi} & Finding agricultural businesses & Directory for basic phones and smartphones & Comparing decisions \\
Information tracking~\cite{chen2025InformationTracking} & Crop planning and record-keeping & Prototyping based on interviews with immigrant farmers & Selling, storage, and assistance programs \\
Corn Growing Degree Day Tool~\cite{angel2017U2U} & Season-long corn management & Current conditions, climate history, and projections & Storage and assistance programs \\
Grain logistics system~\cite{mardaneh2021grain} & Harvesting, storage, and distribution & Mathematical model that compares strategies & Assistance programs; advisor input \\
FMIS~\cite{friedman2024fmis} & Farm data and records & Integrates data from multiple sources & Farmers' notes and remembered observations \\
KRISHI.AI~\cite{dhingra2026krishi} & Crop choice & Feature attribution and counterfactual scenarios & How farmers use the explanations \\
CalcuCaf{\'e}~\cite{leshed2018CalcuCafe} & Production costs & Farmers and technicians calculate together & AI recommendations \\
Small language models~\cite{liu2025smallmodels} & Dairy decision support & Models tested under on-farm computing limits & Control over records and sharing \\
\bottomrule
\end{tabular}
\end{table*}

\textbf{C1. Scattered information and services.} Farmers piece together information from many providers. Farmers in rural China found practical knowledge and market opportunities on short-form video platforms, but the content was fragmented and unreliable~\cite{lu2026ShortFormVideo}. Corn Belt farmers sometimes had to visit an agency in person to learn about program payments~\cite{nowatzke2024CornBelt}. Distance and limited rural infrastructure make such visits harder~\cite{hardy2019ruralhci}, and 42 local Farm Service Agency offices ended 2025 without county staff~\cite{nsac2026USDAStaffing}. Tools such as VideoKheti~\cite{cuendet2013VideoKheti} and eKichabi v2~\cite{raghunath2024EKichabi} ease access to one kind of resource at a time. Research on community intermediaries shows how much people still rely on human help to navigate digital services~\cite{antonio2026intermediaries}. Finding information is thus only part of the problem: farmers also need to judge its relevance, know who offers which service, and reach them.

\textbf{C2. Connected decisions, separate support.} Corn Belt producers use climate information at several decision points, some well before planting~\cite{haigh2015decisionpoints}. Existing tools connect parts of this chain. The Corn Growing Degree Day Tool supports corn management through the season~\cite{angel2017U2U}, and Mardaneh et al.~help farmers compare harvesting, storage, and distribution strategies~\cite{mardaneh2021grain}. Farm management information systems (FMIS) integrate data from multiple sources, yet small and medium-sized farms still rely on spreadsheets, handwritten records, and memory alongside digital tools~\cite{friedman2024fmis}. Outside agriculture, Mesh~\cite{chang2020mesh} and Selenite~\cite{liu2024selenite} help people compare options against shared criteria. What remains less explored is how one interface can show the consequences of a choice across crop planning, selling, storage, and assistance programs together.

\textbf{C3. Advice that is hard to check.} Fit with a farm's conditions and existing practices affects whether farmers adopt decision tools~\cite{rose2016DecisionSupport}. Hemp growers in Florida check advice against local knowledge and trials~\cite{hopf2025HempFarmers}. Other farmers read field data through observations they hold in memory, and some spotted errors in system-generated maps but never recorded the corrections~\cite{friedman2024fmis}. KRISHI.AI uses feature attribution and counterfactual scenarios to show how soil and weather inputs drive a crop recommendation~\cite{dhingra2026krishi}, but its evaluation relies mainly on technical measures. How farmers weigh such explanations against their own observations, and whether explanations help them build judgment over time, remains unclear.

\textbf{C4. AI advice set apart from trusted people.} Farmers interpret information with others. Kenyan farmers exchange agricultural information and trade through social media~\cite{schoemaker2022SocialAgriculture}. CalcuCaf{\'e} builds on such relationships directly, supporting coffee farmers and cooperative technicians in calculating production costs together~\cite{leshed2018CalcuCafe}. The AI recommendation tools we reviewed instead support individual use. They leave open how farmers can bring AI advice, the field information behind it, and their own questions into conversations where the advice can be examined and revised.

\textbf{C5. Limited control over records.} Farmers hold notes and observations that farm software misses, and some face restrictions on accessing their own cloud-based records~\cite{friedman2024fmis}. Collecting farm data also differs from using it: a survey of U.S. corn and soybean farms separates the two~\cite{thompson2021lifecycle}. Concerns about privacy, ownership, and commercial use make farmers reluctant to share data~\cite{wiseman2019FarmersData}, and making farm practices legible to outside institutions is entangled with unequal power~\cite{liu2021Legibility}. Research on agricultural data sovereignty therefore stresses control over how data are accessed, used, and shared, including when sharing does occur~\cite{gil2025sovereignty}. Small language models that run under on-farm computing limits offer a related technical direction~\cite{liu2025smallmodels}, but local computing alone does not give farmers meaningful control over their records.

\subsection{What Existing Systems Cover}
Table~\ref{tab:1} compares nine agricultural systems from the review. Three patterns stand out. First, each system covers part of a farm's work, and none spans production, selling, storage, and assistance programs. Second, the two AI systems, KRISHI.AI and the small language models, were assessed mainly on technical performance rather than on how farmers use their output. Third, only CalcuCaf{\'e} is built around a farmer and an advisor working through a decision together. The parts of connected, checkable, and shared decision support exist, but they sit in separate systems. 

\section{Design Goals}
\label{sec:goals}

\begin{figure*}[t]
\centering
\includegraphics[width=0.64\textwidth]{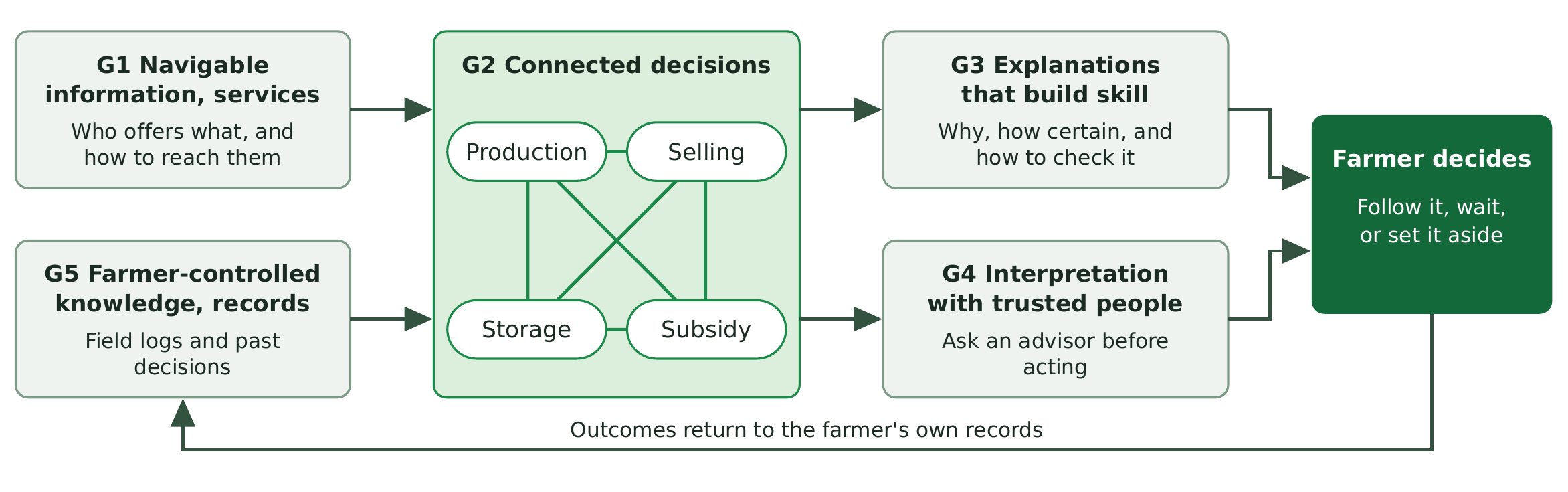} \vspace{-10pt}
\caption{How the five design goals work together. G1 and G5 supply information and records, G2 links four kinds of decisions, and G3 and G4 let the farmer check a recommendation before deciding.}
\Description{Diagram. Goals G1 and G5 feed G2, which links production, selling, storage, and subsidy decisions. G3 and G4 sit between G2 and the farmer, who decides to follow the advice, wait, or set it aside. Outcomes return to the records in G5.}
\label{fig:1}
\end{figure*}

We translated each challenge into one design goal: G1 responds to C1, G2 to C2, and so on. Figure~\ref{fig:1} shows how the goals work together around a decision.

\textbf{G1. Navigable Agricultural Information and Services.} One farming question can send a farmer to several sources and providers. The system should help farmers gather relevant information, understand what each provider offers, and identify how to reach the services they need. Information should lead to someone who can help act on it.

\textbf{G2. Connected Decision-Making.} Decisions about crop production, selling, storage, and subsidies affect one another. The system should help farmers compare these decisions together and see how changing one choice affects the costs, benefits, and feasibility of the others. This calls for one shared plan, not separate tools that each give their own answer.

\textbf{G3. Skill Scaffolding Through Explanations.} Farmers need to know why a recommendation is made and whether it fits their field. The system should show the information and reasoning behind each recommendation, state how certain it is, and suggest a check farmers can do themselves. Explanations should build farmers' own judgment for future decisions, not only their acceptance of the current one.

\textbf{G4. Collaborative Interpretation of AI Recommendations.} Farmers draw on advisors and other trusted people to interpret information. The system should help them bring a recommendation and the relevant field information into these conversations, discuss how the advice fits local conditions, and decide how to act.

\textbf{G5. Empowerment Through Farmer-Controlled Knowledge and Records.} Farmers' observations and past decisions can inform future choices. The system should help farmers record and review them while controlling how the records are used and shared. Farmers should benefit from their own records without having to contribute them to a shared data pool.

\section{AcreWise}
\label{sec:acrewise}

\begin{figure*}[t]
\centering
\includegraphics[width=1.0\textwidth]{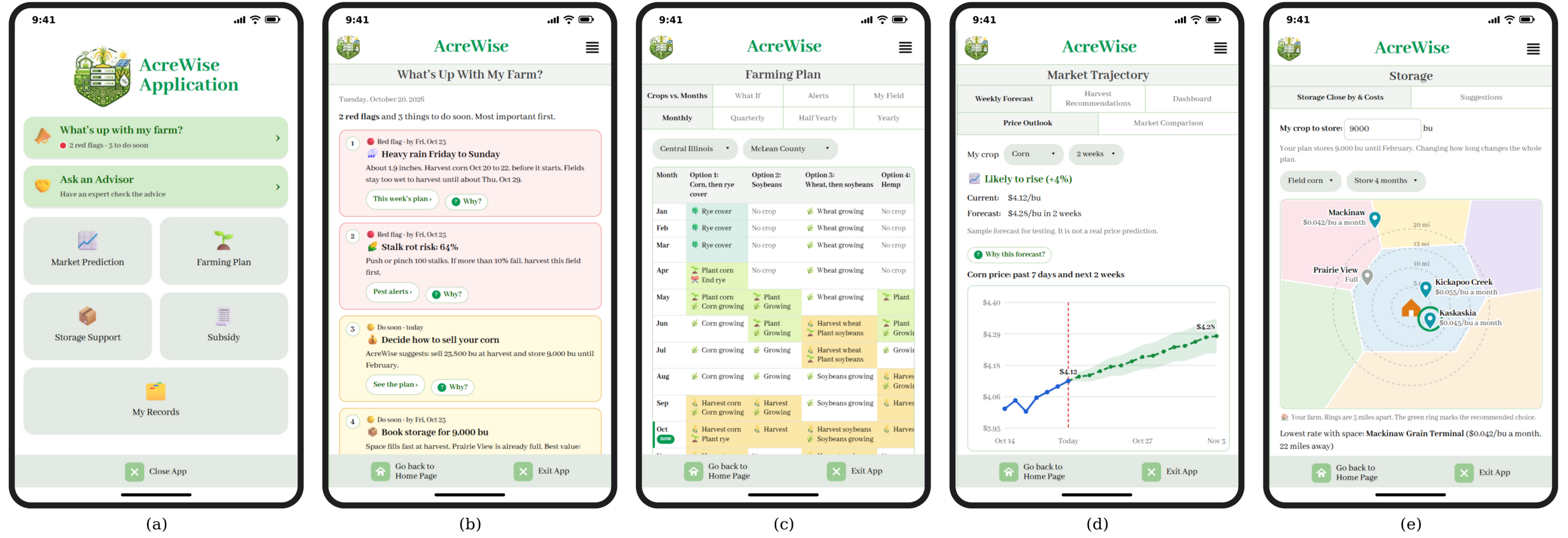} \vspace{-12pt}
\caption{Connecting a harvest-week decision. (a) Home screen with farm status. (b) ``What's Up With My Farm?'' ranks red flags and tasks. (c) Farming Plan compares crop sequences by month. (d) Market Trajectory shows a two-week corn price forecast. (e) Storage Support maps nearby facilities, rates, and availability. All data are examples.} \vspace{-10pt}
\Description{Five phone screens from AcreWise: the home screen, a ranked list of farm alerts, a monthly table of crop sequences, a corn price forecast chart, and a map of nearby storage facilities with monthly rates.}
\label{fig:2}
\end{figure*}

AcreWise is a mobile prototype that brings crop planning, market information, storage, and subsidy support into one place (Figure~\ref{fig:2}). The prototype uses sample data for a fictional 160-acre corn farm in central Illinois during harvest week. Transparent rules on this data stand in for AI-generated advice, so every user meets the same scenario and every recommendation can be traced. AcreWise runs as a web application in phone and computer browsers, with accounts and records stored on a local server.

\subsection{Finding Information and Services (G1)}

The home screen opens on the farm's status and gives access to each module (Figure~\ref{fig:2}a). ``What's Up With My Farm?'' gathers weather, pest, selling, and storage alerts into one list, with the most urgent first (Figure~\ref{fig:2}b).

Find Services lists providers by need, such as soil testing, grain buyers, and USDA programs. Each entry states what the provider offers, how to reach it, the cost, and what to bring. Recommendations also link to relevant providers: an outdated soil test, for example, points to nearby soil labs and a mobile testing request.

\subsection{Connecting a Harvest-Week Decision (G2)}

\begin{figure*}[!t]
\centering
\includegraphics[width=0.7\textwidth]{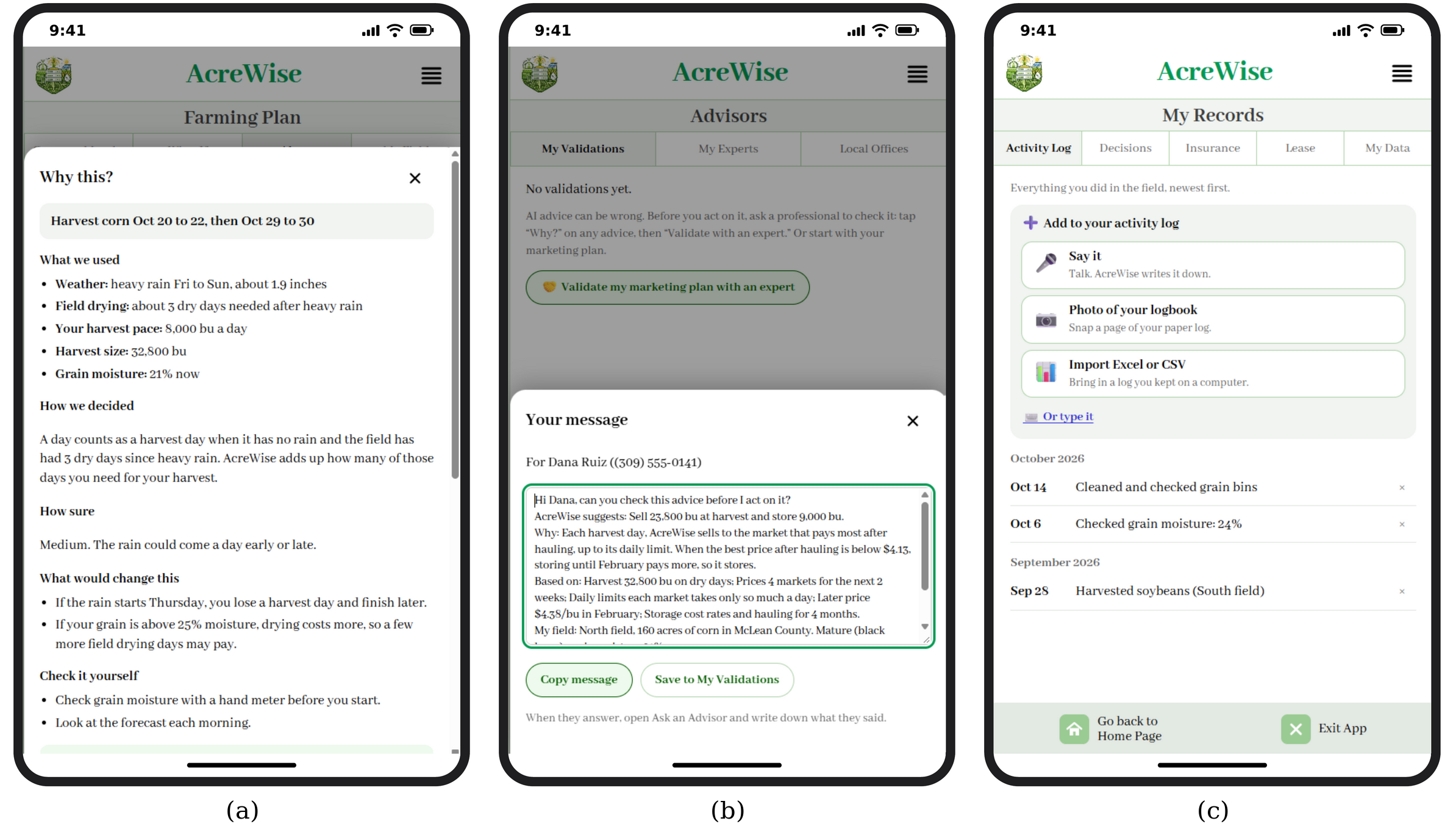} \vspace{-12pt}
\caption{Checking advice and keeping records: (a) ``Why this?'' panel, (b) drafted message to an advisor, and (c) My Records. All data are examples.}
\Description{Three phone screens from AcreWise: a panel explaining a harvest recommendation, a drafted message asking an advisor to check the advice, and an activity log with four ways to add entries.} \vspace{-10pt}
\label{fig:3}
\end{figure*}

Farming Plan compares crop sequences month by month for a chosen region and county, such as corn followed by a rye cover crop, or wheat followed by soybeans (Figure~\ref{fig:2}c). Market Trajectory adds a two-week price forecast with its likely range (Figure~\ref{fig:2}d). These views come together at harvest. In the sample scenario, heavy rain is due Friday to Sunday. AcreWise suggests harvesting on October 20--22 and again on October 29--30, once the field has dried.

That harvest window feeds the marketing plan. On each harvest day, the plan sells to the buyer that pays the most after hauling costs, up to that buyer's daily limit. It stores the rest when the expected later price, minus storage and hauling, beats the best price available now. For a 32,800-bushel harvest, it suggests selling 23,800 bushels at harvest and storing 9,000 until February. Storage Support then opens with those 9,000 bushels and maps nearby facilities, their monthly rates, and whether they are full (Figure~\ref{fig:2}e).

The What If Planner lets farmers change how much to store, when to sell, or the expected yield. It shows how cash at harvest, storage costs, and later income change, and which other modules are affected. It also compares three plans side by side: selling everything at harvest, the AcreWise plan, and the farmer's own settings, including income if the later price is 10\% lower.

\subsection{Checking and Discussing Advice (G3, G4)}

Each recommendation has a ``Why?'' panel (Figure~\ref{fig:3}a). It shows the data used, how the recommendation was reached, how certain it is, what would change it, and how to check it in the field. For the harvest dates, it lists the rain forecast, drying time, harvest pace, and grain moisture, rates its certainty as medium, and suggests testing moisture with a hand meter. It also says what would change the plan: if the rain starts on Thursday, the farmer loses a harvest day. Alerts carry field checks too. The stalk-rot alert asks farmers to push or pinch 100 stalks and to harvest that field first if more than 10\% fail. Farmers then record whether they will follow the recommendation, wait, or set it aside as unsuited to their farm.

From the same panel, farmers can ask someone they trust to check the advice. They pick a person, choose what to include, and add a question. AcreWise drafts a message with the recommendation, its reasons, and field facts, which farmers send through their usual channel (Figure~\ref{fig:3}b). In the scenario, the message tells the advisor how much grain AcreWise suggests selling and storing, the prices behind that split, and the size and condition of the field. Ask an Advisor keeps these discussions, so farmers can record the reply and their final decision.

\subsection{Keeping Records Under Farmer Control (G5)}

My Records holds an activity log and a history of decisions, where farmers can note how each one turned out. Entries can be spoken, photographed from a paper logbook, imported from a spreadsheet, or typed (Figure~\ref{fig:3}c). Farmers choose whether records stay on their device or also sync to the AcreWise server, and whether advisor messages may include them. A setting to use records to improve advice for other farmers is off by default; the prototype stores this choice without sharing any data. Farmers can export or delete their records.

\section{Discussion and Next Steps}
\label{sec:discussion}

\textbf{Tensions among the goals.} Building AcreWise showed us that the goals can pull against each other. Connecting decisions (G2) puts more information on the screen, while explanations (G3) work only if farmers have the time to read them. AcreWise keeps explanations one tap away rather than always visible. Discussing advice (G4) means sharing field facts, while farmer control (G5) limits what leaves the device. AcreWise lets the farmer choose what each message includes and send it themselves. Both choices need testing in use.

\textbf{Implications for design.} The analysis and prototype suggest three directions for AI-mediated farm support. First, connect tools at the decision, not only at the data. Second, pair each recommendation with its uncertainty and a check that farmers can do in the field, so that their own observations can overrule the system. Third, treat advisors as part of the system. A recommendation that travels with its reasons gives an advisor something specific to question.

\textbf{Limitations and next steps.} The prototype represents one crop, one farm type, and one week of the season, on sample data. Its rules stand in for AI-generated advice, so it does not yet show how farmers would handle the errors and shifting outputs of a live model. We are evaluating AcreWise with Illinois farmers through interviews and focus groups, and will report those findings separately.

\bibliographystyle{ACM-Reference-Format}
\bibliography{references}

\end{document}